\documentclass[twocolumn]{aastex631}

\usepackage{amssymb}
\usepackage{graphicx}
\usepackage{booktabs}
\usepackage{CJKutf8}

\newcommand{\icj}{i_{\rm CJ}}
\newcommand{\ise}{i_{\rm SE}}
\newcommand{\dimed}{\sigma_i}

\defcitealias{Liu2026}{Liu26}

\begin{document}

\title{Most Cold Jupiters Have Near-Coplanar Hot Super-Earth Companions}

\author[0009-0007-6412-0545]{Quanyi Liu \begin{CJK*}{UTF8}{gbsn}(刘权毅)\end{CJK*}}
\affiliation{Department of Astronomy, Tsinghua University, Beijing 100084, China}

\author[0009-0007-9015-9451]{Qingru Hu \begin{CJK*}{UTF8}{gbsn}(胡清茹)\end{CJK*}}
\affiliation{Department of Astronomy, Tsinghua University, Beijing 100084, China}

\author[0000-0003-4027-4711]{Wei Zhu \begin{CJK*}{UTF8}{gbsn}(祝伟)\end{CJK*}}
\affiliation{Department of Astronomy, Tsinghua University, Beijing 100084, China}

\correspondingauthor{Quanyi Liu, Wei Zhu}
\email{liu-qy24@mails.tsinghua.edu.cn, weizhu@tsinghua.edu.cn}

\begin{abstract}
We conduct a uniform TESS transit search across 509 cold Jupiter (CJ; $M_{\rm p} < 13\,M_{\rm J}$, $P > 300\,$d) hosts from the Gaia Data Release~4 (DR4) astrometric gold sample, and identify seven hot super-Earths (HSEs; $1 \le R_{\rm p} \le 4\,R_\oplus$, $1 \le P \le 10\,$d) around six stars. Using Gaia DR4 epoch astrometry, we also derive orbital inclinations for 115 radial-velocity (RV) CJs from an earlier study. The joint sample consists of 620 unique CJ hosts and 12 transiting HSEs around ten stars. By explicitly incorporating transit probabilities and TESS detection completeness, we jointly constrain the HSE occurrence enhancement factor $f$ in CJ systems and their mutual inclination distribution. In both samples, CJs with detected HSEs are strongly concentrated near edge-on orbits, yielding a root-mean-square true mutual inclination of $\sigma_i = 16.7^{+5.2}_{-3.7}{}^\circ$. While RV and Gaia CJs are preferentially edge-on and face-on, respectively, the overall inclination distribution remains close to isotropic, so mutual inclinations have a negligible impact on the inferred enhancement, so mutual inclinations have a negligible impact on the inferred enhancement. We measure an HSE enhancement factor of $f = 6.6^{+2.7}_{-2.1}$ (Gaia sample), $6.3^{+3.0}_{-2.3}$ (RV sample), and $6.1^{+1.9}_{-1.6}$ (combined sample), ruling out no enhancement ($f=1$) at $4.8\sigma$ for the combined sample. Accounting for the HSE multiplicity, the fraction of CJ hosts with at least one HSE is $P(\mathrm{HSE}\mid\mathrm{CJ}) = 69^{+21}_{-18}\%$. Thus, most cold Jupiters have nearly coplanar HSE companions, while their inclination--eccentricity distribution points to diverse dynamical origins that warrant further study.
\end{abstract}

\keywords{Exoplanet systems (484); Exoplanet detection methods (489); Astrometry (80); Astrostatistics (1882)}

\section{Introduction}\label{sec:intro}

Just like Jupiter in the Solar System, a giant planet, once present, likely dictates the formation and evolution of the small planets and anchors the architecture of the whole system. While exo-Earths remain somewhat beyond the reach of the current surveys, their bigger brothers, the so-called super-Earths (SEs), have been frequently found and shown to be present around at least 30\% of Sun-like stars \citep{Zhu2018}. Here we use the term super Earth for any planet in the radius range 1--4$R_\oplus$, without further separating it into different categories \citep[e.g., super Earth vs.\ sub-Neptune;][]{Fulton2017}. Whether or not these super Earths have outer Jupiter-like companions is an important question toward the better understanding of their formation and dynamical evolution \citep[e.g.,][]{Schlecker2021, Bitsch2023, Best2024, Huang2025}. See \citet{ZhuDong2021} for further discussions on this issue.

A strong correlation between SEs and cold Jupiters (CJs), defined as massive-than-Saturn planets beyond about 1 au, was first reported in \citet{ZhuWu2018}. Based on a sample of SE hosts with long-baseline radial-velocity (RV) observations, \citet{ZhuWu2018} measured the frequency of CJs around SE hosts, $P(\mathrm{CJ}\mid\mathrm{SE})=32\pm8\%$, which is approximately three times the CJ frequency around field Sun-like stars. A similar result was obtained in \citet{Bryan2019} independently. Subsequent studies showed that the correlation strength may depend on host mass and metallicity \citep[e.g.,][]{Zhu2024, BryanLee2024,Bonomo2025}. See \citet{Lammers2026} and \citet{CuiDR42026} for a compilation of statistical studies on this topic.

The inverse conditional probability, $P(\mathrm{SE}\mid\mathrm{CJ})$, namely the frequency of SEs around CJ hosts, is more directly comparable with models that predict how CJs affect inner-planet formation and survival. Although Bayesian inversion of the early measurements suggested that nearly all CJ systems might host inner SEs \citep{ZhuWu2018, Bryan2019}, that inference carries substantial uncertainty and should nevertheless be directly verified. Direct constraints were initially limited and method-dependent, yielding somewhat contradictory results \citep[e.g.,][]{Herman2019, Rosenthal2022, Liu2026, Ruggieri2026}. Of particular relevance is \citet[hereafter \citetalias{Liu2026}]{Liu2026}, which combined a clean sample of 132 RV-selected CJ hosts with a uniform TESS transit search and detected five hot super-Earths (HSEs; $1\le R_{\rm p}\le4\,R_\oplus$ and $1\le P\le10\,$d) around four stars. After correcting for transit geometry and detection efficiency, \citetalias{Liu2026} measured an occurrence enhancement of $f=6.5^{+3.1}_{-2.3}$ relative to field stars and estimated that approximately 91\% of CJ systems host at least one HSE. The use of two detection methods, namely RV and transit, increases the detection sensitivity and minimizes the impact of potential selection biases.

We now apply the same method of \citetalias{Liu2026} to the sample of astrometrically detected CJs from Gaia Data Release 4 \citep[DR4,][]{gdr4}. The astrometric orbit catalogs of Gaia DR4 provide a large, comparatively homogeneous population of CJs with dynamical masses and orbital inclinations \citep{GaiaDR4Gold2026,sahlmann2026gaia}, and its selection function is distinct from those of RV surveys, thus providing an independent check of the earlier results. Some early studies using Gaia DR4 data have demonstrated an excess of outer giants in systems with small inner planets \citep{Lammers2026} and enhanced close-in small-planet occurrence in broader samples of astrometric giant-host candidates \citep{CuiDR42026}. These studies have confirmed the positive correlation between SE and CJ preliminarily.

With the measured orbital inclinations, the Gaia sample allows us to constrain the orbital architecture of the system in addition to the occurrence rate. 
The orbital architecture, quantified thereafter by the mutual inclination between inner SEs and outer CJs, provides both an independent diagnostic of dynamical history and a source of systematic uncertainty in occurrence estimates based on transit geometry. Earlier works like \citet{Masuda2020} used the transiting Jupiter-sized planets from Kepler mission and inferred a characteristic mutual-inclination dispersion of $\sim12^\circ$, indicating preferential but imperfect coplanarity. Those authors also found smaller inclinations for systems with multiple transiting inner planets than for transit singles \citep[see also][]{Herman2019}. Prior to Gaia DR4, studies have also tried to combine RV and Hipparcos--Gaia accelerations to infer the mutual inclinations of individual systems as well as an ensemble of them \citep[e.g.,][]{DeRosa2020, Xuan2020, Xiao2026}. Upon the release of Gaia DR4 data, several quick studies have been conducted based on the known and selective sample of systems hosting both close-in planets and distant CJs: \citet{hu2026threedimensional} shows that the HD 50554 system, previously thought to have a fairly large mutual inclination, is in fact pretty flat; \citet{Masuda2026} infers a typical dispersion in mutual inclinations of $\sim15^\circ$ from 13 transiting-SE systems; and \citet{Dai2026} claims that large mutual inclinations among 21 transiting-planet systems are confined to hot singles, with warm planets and compact multis consistent with coplanarity. Together, these studies suggest that, with few exceptions, known systems containing both close-in SEs and distant CJs are preferentially coplanar.

Although the occurrence rate and the mutual inclination distribution have been studied separately, no existing studies have been able to constrain them jointly from a single statistical sample. The present paper closes the gap. We extend \citetalias{Liu2026} to 509 predominantly K-dwarf hosts from the Gaia DR4 astrometric gold sample, a nearly independent sample approximately four times larger than the original RV sample. Our uniform TESS search identifies seven HSEs around six hosts. This Gaia sample alone allows us to constrain the enhancement factor of HSEs because of the presence of CJs while simultaneously measuring the distribution of mutual inclinations between HSEs and CJs. Making use of the Gaia epoch astrometry, we further derive orbital inclinations for 115 RV-selected CJs and find consistent occurrence and inclination results. The combined sample is then used to derive even tighter constraints on the occurrence and mutual inclination parameters.

This paper is organized in the following way. Section~\ref{sec:sample} details the construction of the Gaia-selected CJ sample, Section~\ref{sec:search} presents our TESS transit search and the efficiency calculation, Section~\ref{sec:stats} presents our results on the occurrence enhancement and mutual inclination distribution from the Gaia sample, and Section~\ref{sec:joint} is our joint constraints with RV and Gaia samples. Our results are summarized and discussed in Section~\ref{sec:discussion}.
\section{The GDR4 Cold Jupiter Sample}\label{sec:sample}

Our parent population comprises 566 cold Jupiter (CJ) host stars from the official Gaia Data Release~4 (DR4) single-orbit astrometric exoplanet gold sample (\texttt{gaiadr4.\allowbreak nss\_\allowbreak orbital\_\allowbreak alternative\_\allowbreak validation\_\allowbreak criteria\_\allowbreak k1\_\allowbreak a0}; \citealt{GaiaDR4Gold2026}). We select all entries flagged \texttt{gold\_sample=true} with dark-inversion companion masses $M_{\rm dark} < 13\,M_{\rm J}$. By construction, the \texttt{K1A0} gold catalog requires $d < 200\,$pc, $300 \le P < 3000\,$d, and the dark-companion validation cuts $P_{\rm dark} \ge 0.90$ and $C_{\rm bright} < 0.10$.

From this initial catalog of 566 Gaia DR4 CJ systems, we construct our statistical sample by applying six sequential selection criteria, summarized in Table~\ref{tab:funnel}:
\begin{enumerate}
    \item \textit{Public TESS light-curve availability.}
    We begin by cross-matching the 566 Gaia DR4 hosts with the TESS Input Catalog \citep[TIC v8.2,][]{Stassun2019}. For each host, we map its DR4 \texttt{source\_id} to Gaia DR3 using \texttt{gaiadr4.\allowbreak dr3\_\allowbreak neighbourhood}, then to Gaia DR2 via \texttt{gaiadr3.\allowbreak dr2\_\allowbreak neighbourhood}. We match the resulting DR2 identifier against the TIC numbers and retain the closest probable match.
    
    Gaia DR4 CJ hosts are substantially fainter (median $T_{\rm mag} \approx 11.1$) than typical RV-selected CJ hosts \citep{Liu2026}. Whereas brighter targets generally have short-cadence light curves from the TESS Science Processing Operations Center (\texttt{SPOC}; \citealt{Jenkins2016}), fainter targets are predominantly covered by Full-Frame Image (FFI) products from \texttt{TESS-SPOC} \citep{Caldwell2020} and the Quick-Look Pipeline (\texttt{QLP}; \citealt{Huang2020,Kunimoto2022}). To avoid target-selection biases and maximize completeness, we incorporate all publicly available light curves across \texttt{SPOC}, \texttt{TESS-SPOC}, and \texttt{QLP}, excluding 12 stars with no public TESS photometry.

    \item \textit{Cold Jupiter classification.}
    Following \citetalias{Liu2026}, we define a CJ as a giant companion with mass $0.3 < M_{\rm p} < 13\,M_{\rm J}$, orbital period $P > 300\,$d, and semimajor axis $a < 10\,$au. All 554 TESS-observed gold systems automatically satisfy these bounds (spanning $M_{\rm dark} = 0.84\text{--}12.99\,M_{\rm J}$, $P = 302\text{--}2918\,$d, and $a = 0.82\text{--}3.68\,$au), so no targets are removed at this step.

    \item \textit{Host property cut.}
    We follow \citetalias{Liu2026} and require main-sequence hosts with stellar mass $0.6 < M_\star/M_\odot < 1.4$ and radius $R_\star < 2\,R_\odot$, adopting TIC~v8.2 \citep{Stassun2019} values updated with NASA Exoplanet Archive (NEA; \citealt{Christiansen2025}) default parameters where available. This removes 8 stars.

    \item \textit{Exclusion of known inner giant planets.}
    Systems harboring hot or warm giant planets ($P < 300\,$d and $M_{\rm p} > 0.3\,M_{\rm J}$ or $R_{\rm p} > 8\,R_\oplus$) are excluded because inner giants can strongly sculpt or suppress close-in small planets and complicate the interpretation of the HSE--CJ relation \citepalias{Liu2026}. This removes 3 systems: HD~147018, TOI-2537, and TIC~286696849.

    \item \textit{Close binary cut.}
    We exclude systems with resolved, bound stellar companions at projected separations $a_\perp < 300\,$au, identified via \citet{ElBadry2021} with $R_{\rm chance} < 0.01$, Gaia DR4 \texttt{nss\_resolve\_pair} and its supplement (\texttt{\_supp}) \citep{GaiaDR4Resolved2026}, common-proper-motion pairs in \texttt{nss\_multiplicity} with consistent parallaxes ($<5\sigma$). This removes 10 close binary hosts.

    \item \textit{Photometric contamination cut.}
    Flux from unresolved or background stars within $21''$ TESS pixels reduces transit sensitivity and complicates vetting. We therefore exclude 24 targets with TIC~v8.2 \texttt{contratio} $> 1.0$, for which contaminating flux exceeds target flux.\end{enumerate}

\begin{deluxetable}{lcc}[t]
\tablecaption{Step-by-step sample selection of the Gaia cold Jupiter sample. \label{tab:funnel}}
\tablehead{
\colhead{Selection Step} &
\colhead{Remaining} &
\colhead{Removed} \\[-4pt]
\colhead{} &
\colhead{Hosts} &
\colhead{Hosts}
}
\startdata
0. GDR4 gold & 566 & \nodata  \\
1. Public TESS light curve & 554 & 12  \\
2. Cold Jupiter classification & 554 & 0  \\
3. Host property cut & 546 & 8  \\
4. No inner giant planet & 543 & 3  \\
5. No close binary & 533 & 10  \\
6. Photometric contamination cut & 509 & 24  \\
\hline
\enddata
\end{deluxetable}

\begin{figure*}[t]
\centering
\includegraphics[width=0.92\textwidth]{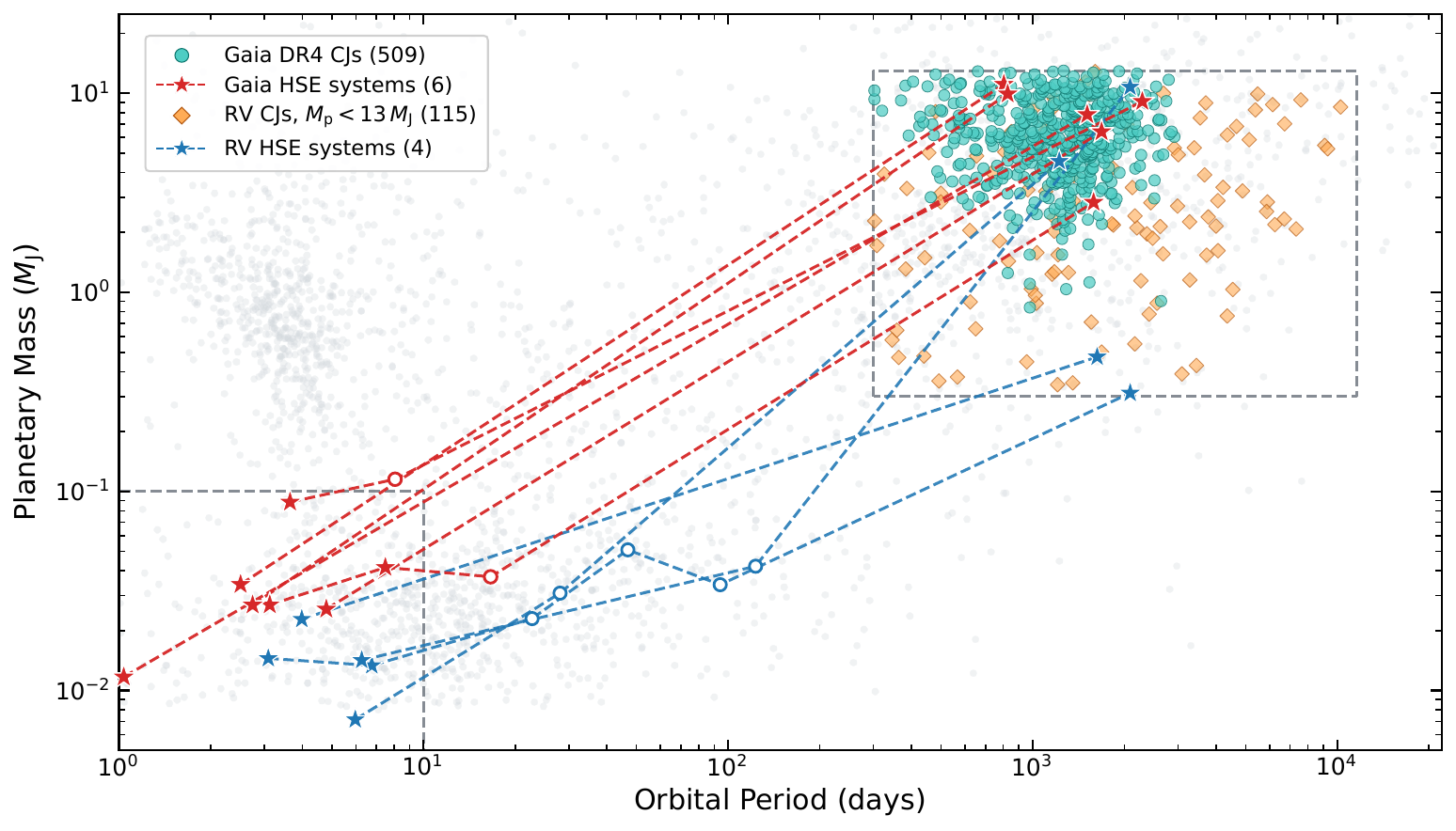}
\caption{Planet mass versus orbital period for our statistical samples of 509 Gaia DR4 cold Jupiter systems (cyan circles) and 115 RV cold Jupiter systems with inclination measurements from \citetalias{Liu2026} (orange diamonds; Section~\ref{sec:joint}), overlaid on the confirmed exoplanet population from the NASA Exoplanet Archive (gray dots). Dashed rectangles denote the parameter domains adopted for hot super-Earths ($1 \le P \le 10\,$d; $1 \le R_{\rm p} \le 4\,R_\oplus$, converted into masses) and cold Jupiters ($P > 300\,$d, $0.3 < M_{\rm p} < 13\,M_{\rm J}$). Colored symbols and connecting lines highlight systems in the Gaia and RV samples that also host inner transiting HSEs, including additional confirmed companions outside the HSE box (open circles). The masses of K2-284~b, TIC~390586021~b, TOI-7382.01, and HD~50554~c are estimated from the empirical mass--radius relation of \citet{ChenKipping2017} as no direct mass measurements are available.}\label{fig:sample_mp}
\end{figure*}

Our final sample comprises 509 GDR4 CJ hosts, whose complete astrometric orbital solutions are retrieved from the GDR4 non-single-star orbit tables. Only ten CJs in our sample---Kepler-94~c, 14~Her~b, HD~73267~b, HD~108341~b, HD~113538~c, HD~114386~b, HD~142022~A~b, HD~143361~b, HD~171238~b, and Gaia-4~b---were previously known and included in NEA, demonstrating that GDR4 delivers a largely new, independent CJ sample for studying the inner--outer correlation. Key properties of the sample are listed in Table~\ref{tab:catalog}, and its mass--period distribution is shown in Figure~\ref{fig:sample_mp}.

Cross-matching our 509 hosts with the TESS Objects of Interest (TOI; \citealt{Guerrero2021}) catalog and NEA identifies four systems with confirmed small inner transiting planets---TOI-1260~b, c, and d \citep{Georgieva2021}; TOI-1533~b and c \citep{Mantovan2026}; K2-284~b \citep{David2018}; and Kepler-94~b \citep{Marcy2014}---plus one TESS candidate, TOI-7382.01 around TIC~124128680. Our uniform blind transit search of all 509 stars (Section~\ref{sec:search}) recovers all these planets, except TOI-1260 d as its orbital period exceeds 10\,d. Additionally, we also identify TIC~390586021~b, a transiting sub-Neptune absent from the TOI catalog and independently validated by \citealt{Lafarga:2026}. Given TESS detection completeness and the small sample, we restrict our statistical analysis to the hot super-Earth (HSE) domain of \citetalias{Liu2026}: $1 \le P \le 10\,$d and $1 \le R_{\rm p} \le 4\,R_\oplus$. This yields 7 inner HSEs around 6 hosts (Figure~\ref{fig:sample_mp}).

\begin{deluxetable}{lrrr}[t]
\tablecaption{Catalog of the 509 Gaia DR4 CJ Hosts in our statistical sample.\label{tab:catalog}}
\tablehead{
\colhead{Gaia ASOI ID} &
\colhead{TIC ID} &
\colhead{$i_{\rm CJ}$} &
\colhead{$\sigma_{i_{\rm CJ}}$} \\[-4pt]
\colhead{} &
\colhead{} &
\colhead{(deg)} &
\colhead{(deg)}
}
\startdata
Gaia-ASOI-00047 & 166669918 & 121.43 &  2.80 \\
Gaia-ASOI-00074 & 148819972 &  39.82 & 24.62 \\
Gaia-ASOI-00075 & 422214062 & 113.05 & 10.44 \\
Gaia-ASOI-00077 &  37254081 &  53.57 & 11.80 \\
Gaia-ASOI-00078 & 249752378 &  88.94 &  8.20 \\
\nodata & \nodata & \nodata & \nodata \\
\enddata
\tablecomments{Values of $i_{\rm CJ}$ and $\sigma_{i_{\rm CJ}}$ are retrieved directly from \texttt{gaiadr4.nss\_two\_body\_orbit} and \texttt{gaiadr4.nss\_two\_body\_orbit\_supp}. This table is available in its entirety in machine-readable form.}
\end{deluxetable}

There are a few noticeable differences between this Gaia-selected CJ sample and the RV-selected CJ sample of \citetalias{Liu2026}. First, this Gaia-selected sample is nearly four times larger in size and has very few overlaps (specifically, four) with the RV-selected sample, so this new sample provides an independent and more robust check of the result of \citetalias{Liu2026}. Second, the Gaia-selected sample is dominated by K dwarfs \citep{GaiaDR4Gold2026}, whereas the RV-selected sample is dominated by G dwarfs. The Gaia-selected CJs are predominantly super Jupiters and thus on average more massive than the RV-selected CJs. These differences in stellar and planetary properties are then useful in evaluating the robustness of the SE-CJ correlation. Last but not least, all Gaia-selected CJs have orbital inclinations determined by astrometry. These allow us to infer the mutual inclination distribution between close-in SEs and distant CJs in a statistical way, as will be shown in Section~\ref{sec:sigmai}.

\section{Transit Search and Detection Completeness} \label{sec:search}

\begin{figure}[t]
\centering
\includegraphics[width=\columnwidth]{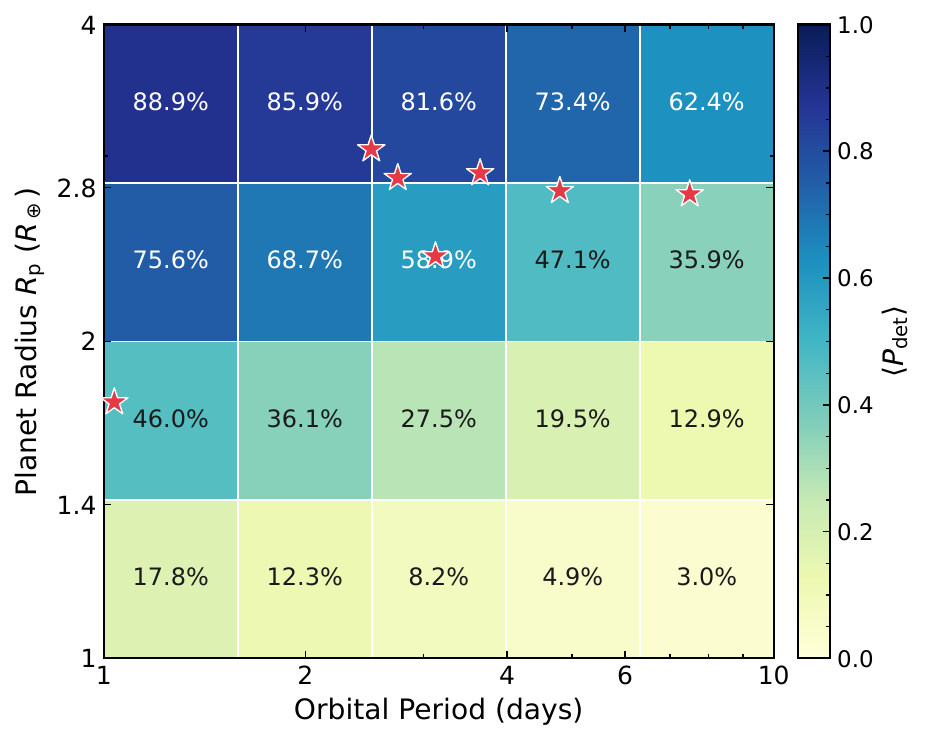}
\caption{Sample-averaged transit detection efficiency $\langle P_{\rm det} \rangle$ across the 509 Gaia DR4 CJ hosts from 101,800 blind injection--recovery trials over the $5 \times 4$ log-uniform period--radius grid. Filled red stars denote the seven inner HSEs in our sample.}\label{fig:sensitivity}
\end{figure}

We conduct a blind transit search and per-star injection--recovery tests for the Gaia-selected hosts over the HSE domain ($1 \le P \le 10\,$d, $1 \le R_{\rm p} \le 4\,R_\oplus$). We assemble TESS light curves available as of 2026 December 8 from the Mikulski Archive for Space Telescopes (MAST). For each target and sector, we select one light curve in order of preference from SPOC, TESS-SPOC, and QLP. We use 822 SPOC light curves for 239 stars, 1,559 TESS-SPOC light curves for 380 stars, and 846 QLP light curves for 297 stars. A given star may contribute light curves from different pipelines in different sectors. To put all pipelines on the same undiluted transit-depth scale, we use crowding-corrected \texttt{PDCSAP\_FLUX} for SPOC and TESS-SPOC and correct QLP \texttt{SAP\_FLUX} deviations using each sector’s \texttt{CROWDSAP} $= F_\star/(F_\star+F_{\rm bg})$. For each sector, we then remove outliers and flatten the light curve with \texttt{wotan} biweight detrending \citep{Hippke2019}, following \citetalias{Liu2026}.

Our blind transit search closely follows that of \citetalias{Liu2026}. Each combined light curve is searched iteratively with up to three passes using Box Least Squares (BLS; \citealt{Kovacs2002}), requiring a pink-noise signal-to-noise ratio $\mathrm{S/N}_{\rm pink} > 9$ \citep{Pont2006,Hartman2016} and a local $\mathrm{BLS/floor} > 9$, with an odd--even depth check to prevent half-period aliasing. We adopt the optimal $f^{1/3}$ BLS period grid of \citet{Ofir2014} rather than a fixed uniform grid in \citetalias{Liu2026}, because this optimal period grid achieves better sensitivity for our fainter Gaia hosts ($T_{\rm mag} \approx 11.1$), especially at longer periods ($P \gtrsim 4\,$d).

Our blind search recovers all seven confirmed short-period ($P < 10\,$d) transiting planets and one candidate planet, as already mentioned in Section~\ref{sec:sample}. The candidate planet, TOI-7382.01, has a radius $R_{\rm p}=1.75R_\oplus$ and an orbital period of $1.037$\,d. Although a more rigorous validation is needed to firmly establish the planetary nature of the candidate, inspections of the TESS images show no detectable centroid changes between in- and out-transit, and Gaia epoch photometry is able to rule out the possibility that the transit signal is due to an eclipsing binary within the TESS aperture.
\footnote{According to \texttt{TESS-Cont} \citep{tesscont}, stars within the TESS aperture should have eclipsing depth $>8\%$ in order to explain the transit signal on target. Binned at the orbital period of the candidate, Gaia photometry shows no such events on any of the contaminating stars.}
We therefore treat this candidate as a real planet hereafter. Altogether, our subsequent statistical analysis uses seven transiting HSEs around six CJ hosts (excluding TOI-1533~c, which has $R_{\rm p} > 4\,R_\oplus$ and impact parameter $b > 0.9$; \citealt{Mantovan2026}), the properties of which are summarized in Table~\ref{tab:hse_hosts}. Signals on 20 additional targets exceed both detection thresholds. After inspecting the light curves and the pixel data, we attribute these signals to baseline variability or contamination from nearby eclipsing binaries. The exclusion or not of these targets from the CJ sample has minimal impact on the derived statistics.

To estimate per-star detection sensitivity $P_{\rm det}(P, R_{\rm p})$, we mask known transits and use \texttt{batman} \citep{Kreidberg2015} to inject synthetic circular transits integrated over each sector's exposure time. For each star, we sample transit parameters following \citetalias{Liu2026} and apply the same blind BLS pipeline and recovery criteria to all 200 trials. Figure~\ref{fig:sensitivity} shows the sample-averaged detection efficiency map, with a grid-wide mean of $\langle P_{\rm det} \rangle = 43\%$. These average sensitivities are typically lower than those in \citetalias{Liu2026} for the RV-selected sample, presumably because of the faintness of Gaia stars.
In particular, the sensitivity drops substantially from 2--4$R_\oplus$ to 1--2$R_\oplus$, resulting in no detection of small HSE beyond $\sim$2-d orbits. The implications of this to the derived statistics will be discussed in Section~\ref{sec:joint}.

\begin{deluxetable*}{llccccccc}[t]
\tablecaption{Properties of the six transiting HSE hosts in the 509 Gaia DR4 CJ sample.\label{tab:hse_hosts}}
\tablehead{
\colhead{Host} &
\colhead{TIC ID} &
\colhead{$N_{\rm HSE}$} &
\colhead{$P_{\rm HSE}$} &
\colhead{$R_{\rm HSE}$} &
\colhead{$P_{\rm CJ}$} &
\colhead{$M_{\rm CJ}$} &
\colhead{$i_{\rm CJ}$} &
\colhead{Ref}\\[-4pt]
\colhead{} &
\colhead{} &
\colhead{} &
\colhead{(d)} &
\colhead{($R_\oplus$)} &
\colhead{(d)} &
\colhead{($M_{\rm J}$)} &
\colhead{(deg)} &
\colhead{}
}
\startdata
Kepler-94 & 123309556 & 1 & 2.508 & 3.05 & 804.2 & 11.10 & $112.42 \pm 5.29$ & (1)(2)\\
TIC~390586021 & 390586021 & 1 & 2.747 & 2.86 & 827.6 & 9.93 & $96.49 \pm 3.21$ & (1)(3)\\
TOI-7382 & 124128680 & 1 & 1.037 & 1.75 & 1510.0 & 7.82 & $81.41 \pm 1.94$ & (1)(4)\\
TOI-1260 & 355867695 & 2 & 3.127, 7.493 & 2.41, 2.76 & 1584.8 & 2.83 & $87.95 \pm 3.54$ & (1)(5)\\
K2-284 & 5882269 & 1 & 4.795 & 2.78 & 1683.1 & 6.41 & $90.65 \pm 5.32$ & (1)(6)\\
TOI-1533 & 345143460 & 1 & 3.646 & 2.89 & 2290.4 & 9.11 & $88.09 \pm 3.96$ & (1)(7)\\
\enddata
\tablecomments{References: (1) \citet{GaiaDR4Gold2026}; (2) \citet{Weiss2024}; (3) \citet{Lafarga:2026}; (4) This work; (5) \citet{Lam2023}; (6) \citet{David2018}; (7) \citet{Mantovan2026}.}
\end{deluxetable*}

\section{Occurrence Rate and Mutual Inclination}\label{sec:stats}

\subsection{Statistical Methods} \label{sec:methods}

The unique advantage of the Gaia-selected CJ sample is that we can now directly constrain the distribution of mutual inclinations between HSEs and CJs in addition to the conditional occurrence rate, compared to the RV-selected sample of \citetalias{Liu2026}.

We parameterize the distribution of true mutual inclination, $\Delta i$, with a von Mises-Fisher distribution \citep{Fisher1953},
\begin{equation} \label{eqn:fisher}
p(\Delta i \mid \kappa) = \frac{\kappa}{2\sinh\kappa}\, e^{\kappa\cos\Delta i}\sin\Delta i.
\end{equation}
Instead of using the concentration parameter $\kappa$ itself, we use the root-mean-square of $\Delta i$, $\dimed$, for easier interpretation
\begin{equation} \label{eqn:sigmai}
\sigma_i \equiv \sqrt{\langle \sin^2\Delta i\rangle} = \sqrt{\frac{2}{\kappa}\left( \coth{\kappa}-\frac{1}{\kappa} \right)}.
\end{equation}
This mutual inclination distribution smoothly spans from coplanar ($\sigma_i \to 0^\circ$ and $\kappa \to \infty$) to isotropic ($\sigma_i \to \sqrt{2/3}\,\mathrm{rad} \approx 46.8^\circ$ and $\kappa \to 0$) distributions. At the limit of large $\kappa$, the Fisher distribution converges to the Rayleigh distribution with a scale parameter $\kappa^{-1/2} \approx \sigma_i/\sqrt{2}$ \citep{Tremaine2012, Zhu2018}. This scale parameter is sometimes used in other studies to quantify the mutual inclination distributions \citep[e.g.,][]{Masuda2020, Xiao2026, Masuda2026}.

For a CJ with inclination $\icj$ and a given mutual inclination $\Delta i$, the orbital inclination of the inner HSE can be given by
\begin{equation} \label{eqn:ise}
\cos i_{\rm SE} = \cos i_{\rm CJ}\cos\Delta i + \sin i_{\rm CJ}\sin\Delta i\cos\Delta\Omega .
\end{equation}
Here $\Delta\Omega$ is the relative nodal angle, which is uniformly distributed over $[0, 2\pi)$. Whether the simulated HSE transits the star or not can be determined by our transit criterion as used in the transit search
\begin{equation}\label{eq:ptr}
    |\cos\ise|\leq 0.9R_\star/a .
\end{equation}
The use of $0.9R_\star/a$ is to avoid (nearly) grazing transits \citepalias{Liu2026}. We also randomly sample $\icj$ from the GDR4 measurements in order to account for its (sometimes large) uncertainty. For a given $\sigma_i$, we randomly generate $10^6$ combinations of $\Delta i$, $\Delta\Omega$, and $\icj$ for each CJ system to evaluate its transit probability, $P_{\rm tr}(P, \dimed)$. If the inner and outer orbits are nearly coplanar, an HSE is much more likely to transit when the CJ is nearly edge-on. As $\sigma_i$ increases, the transit probability decreases for these systems and increases for other systems farther from edge-on.

\begin{figure}[t]
\centering
\includegraphics[width=\columnwidth]{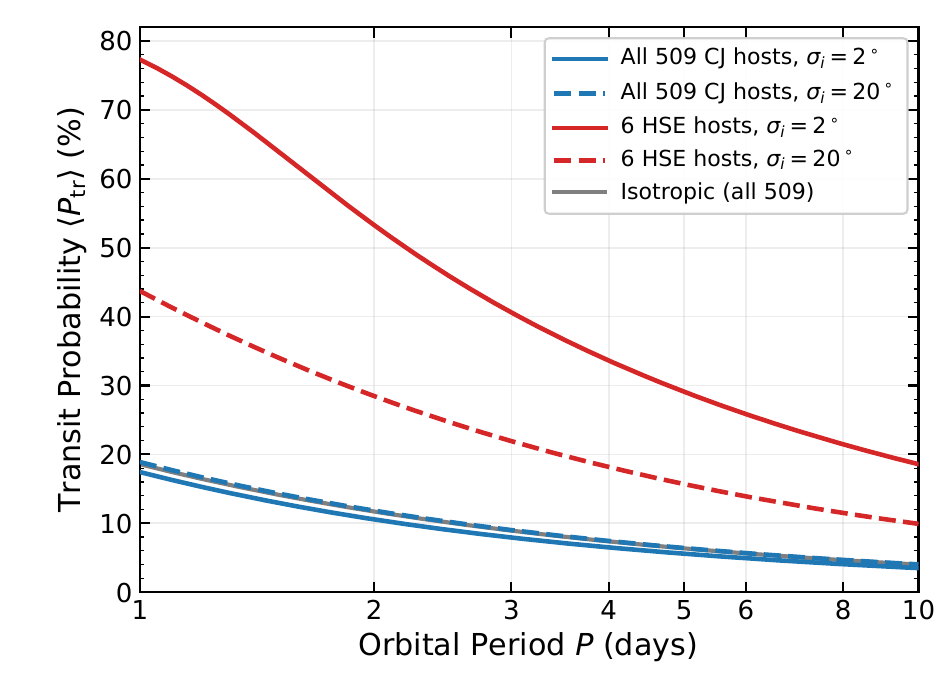}
\caption{Mean geometric transit probability of an inner planet as a function of orbital period for all 509 Gaia-selected CJ hosts (blue) and the six hosts of transiting HSEs (red). Solid and dashed curves show $\sigma_i=2^\circ$ and $20^\circ$, respectively. The gray curve gives the isotropic prediction for the full sample and nearly coincides with the blue dashed curve. Each star contributes equally to its sample mean.}\label{fig:ptr}
\end{figure}

Figure~\ref{fig:ptr} illustrates the average transit probabilities of both the full sample and the subset of HSE hosts as functions of orbital periods for two chosen $\sigma_i=2^\circ$ and $20^\circ$. The full sample is nearly insensitive to the change of $\sigma_i$ primarily because the observed $\icj$ distribution is very close to isotropic. The six HSE hosts, on the other hand, all have CJs close to edge-on orbits (Table~\ref{tab:hse_hosts}), making this subset very sensitive to the variation of $\sigma_i$. For example, for a typical period $P=5\,$d, increasing $\sigma_i$ from $2^\circ$ to $20^\circ$ reduces the mean transit probability for the six HSE hosts from 29.1\% to 15.7\%, a nearly factor-of-two change. This demonstrates the sensitivity of the HSE hosts to the mutual inclination distribution.

With the transit probability estimated above, the rest of the procedure follows closely that of \citetalias{Liu2026}. In short, we obtain the expected number of detectable transiting HSEs around star $j$, under the assumption of no correlation,
\begin{equation}\label{eq:lambdaj}
\lambda_j(\dimed) = \sum_{P,\,R_{\rm p}} \eta_{\rm HSE}(P, R_{\rm p})\, P_{{\rm det},j}(P, R_{\rm p})P_{{\rm tr},j}(P,\,\dimed).
\end{equation}
Here $\eta_{\rm HSE}$ is the HSE occurrence rate for field stars, and $P_{\rm det}(P, R_{\rm p})$ is the per-star detection efficiency (Section~\ref{sec:search}). The total expected number of detections across the full sample of $N_{\rm tot}$ stars is then
\begin{equation}
    \bar{N}_{\rm exp}(\dimed) = \sum_{j=1}^{N_{\rm tot}} \lambda_j(\dimed) .
\end{equation}
Following \citetalias{Liu2026}, the posterior distribution of the enhancement factor $f$ follows a gamma distribution with a shape parameter $N_{\rm HSE}+1$ and a rate parameter $\bar{N}_{\rm exp}(\dimed)$
\begin{equation}\label{eq:lik_rate}
P\left(f \mid \dimed\right)=\frac{\bar{N}_{\mathrm{exp}}^{N_{\mathrm{HSE}}+1}}{\Gamma\left(N_{\mathrm{HSE}}+1\right)} f^{N_{\mathrm{HSE}}} e^{-f \bar{N}_{\mathrm{exp}}},
\end{equation}
with $N_{\rm HSE}$ the actual number of HSE detections in the sample. The enhancement factor therefore depends on the mutual inclination distribution, which is controlled by $\dimed$. However, as shown later, the distribution of the CJ inclinations, $\icj$, is so close to isotropic that the dependence of the enhancement factor on $\dimed$ is largely suppressed.

The mutual inclination distribution can be constrained by the subset of CJs with detected HSEs, $\{i_{\rm CJ}\}_{\rm sub}$. After taking into account the transit probability, the detection efficiency, the intrinsic occurrence map, and the statistical uncertainty of the GDR4 $\icj$, one finds that the likelihood of producing the subset of observed HSE-CJ systems is given by
\begin{equation} \label{eqn:likelihood-sigmai}
\mathcal{L}_{\rm incl}(\{i_{\rm CJ}\}_{\rm sub}\mid\dimed) \propto \prod_{k=1}^{N_{\rm sys}} \lambda_k(\dimed) ,
\end{equation}
where $N_{\rm sys}$ is the number of CJ systems with detected transiting HSEs. Transiting HSEs can be found around CJs with a wide range of inclinations for a large $\dimed$, whereas they will be preferentially found around CJs with $\icj\approx90^\circ$ for a small $\dimed$. Our approach is effectively similar to that of \citet{Masuda2026}, except that we have also incorporated the detection efficiency and the intrinsic occurrence map. These are necessary for rigorous statistics and can only be derived by our starting from a parent CJ sample.

\begin{figure*}[t]
\centering
\includegraphics[width=0.49\textwidth]{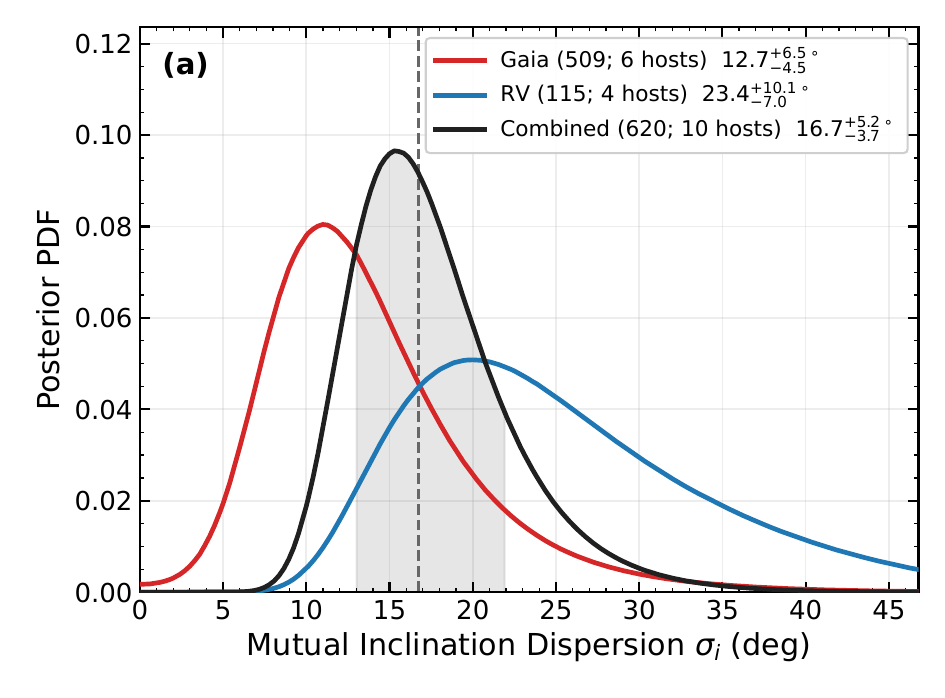}\hfill
\includegraphics[width=0.49\textwidth]{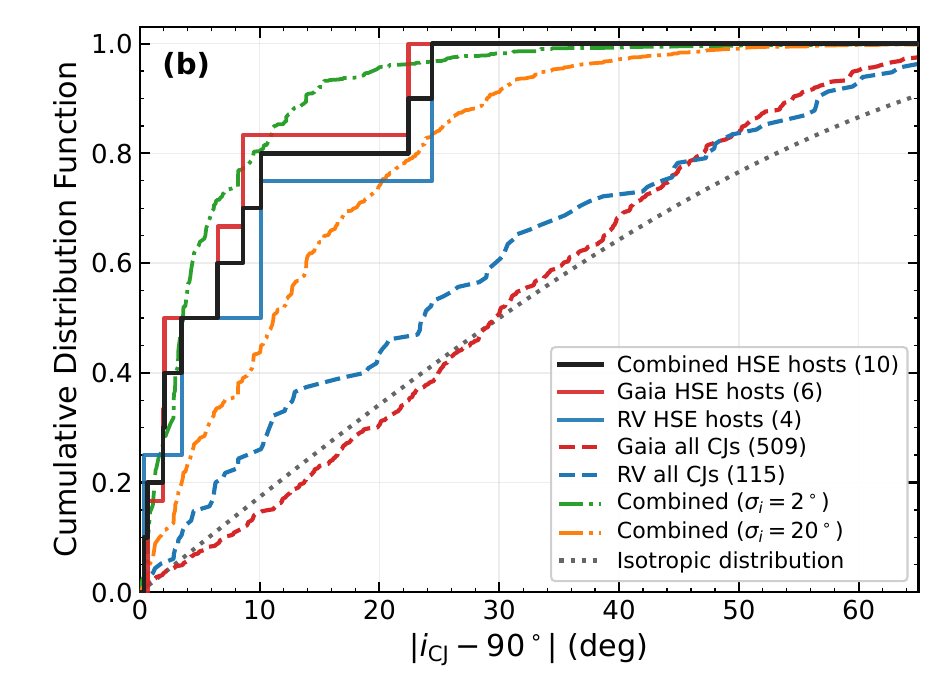}
\caption{Constraints on the inner--outer mutual inclination. 
(a) Posterior distributions of $\sigma_i$ for the 509 Gaia-selected CJ hosts (red), the 115 RV-selected CJ hosts with $M_{\rm p} < 13\,M_{\rm J}$ (blue), and the 620 distinct hosts in the combined sample (black). The dashed line and shaded region mark the median and central 68\% credible interval of the joint posterior. We discuss the RV and combined samples in Section~\ref{sec:joint}.
(b) Cumulative distributions of $|i_{\rm CJ}-90^\circ|$ for the observed HSE hosts (solid step curves: six Gaia hosts in red, four RV hosts in blue, and ten combined hosts in black) compared with the parent CJ populations (dashed curves: 509 Gaia CJs in red and 115 RV CJs in blue). The green and orange dash-dotted curves show the completeness-weighted model predictions for the combined sample at $\sigma_i=2^\circ$ and $20^\circ$, respectively, and the gray dotted curve shows the analytical isotropic distribution ($\sin|i_{\rm CJ}-90^\circ|$). This plot confirms that RV and astrometry favor the detections of close-to edge-on and face-on orbits, respectively.} \label{fig:mutual_incl}
\end{figure*}

\subsection{Mutual Inclination Distribution} \label{sec:sigmai}

As seen from Table~\ref{tab:hse_hosts}, five of the six HSE hosts (83.3\%) have outer CJ orbits within $10^\circ$ from edge-on. This fraction is substantially higher than that of the overall CJ sample, in which only 68 of 503 (13.5\%) have $\icj$ in the same range. These numbers are already strong indications that HSEs are close to coplanar with the outer CJ companions.

We now apply Equation~(\ref{eqn:likelihood-sigmai}) to derive the statistical distribution of the mutual inclination parameter $\dimed$. Adopting a uniform prior on $\sigma_i$ from zero to the isotropic limit of $\sqrt{2/3}\,{\rm rad}\approx46.8^\circ$, we obtain the posterior of $\sigma_i$, which is shown in Figure~\ref{fig:mutual_incl}(a). The posterior yields a median and $1\sigma$ credible interval of $\sigma_i=12.7^{+6.5}_{-4.5}{}^\circ$ and a maximum-likelihood peak at $11.0^\circ$. Figure~\ref{fig:mutual_incl}(b) visualizes this alignment directly by comparing the cumulative $|i_{\rm CJ} - 90^\circ|$ distribution of the six observed HSE hosts against the full 509-star parent sample and completeness-weighted model predictions. The observed step curve rises steeply below $10^\circ$, falling between the $\sigma_i = 2^\circ$ and $20^\circ$ predictions while departing sharply from isotropy.

\subsection{Enhanced HSE Occurrence Rate}\label{sec:enhancement}

We adopt the \textit{Kepler}-based occurrence rate of \citet{ZhuDong2021}, $\eta_{\rm ZD21}=13.52\%$, as our fiducial baseline for the full HSE parameter range ($1\text{--}10\,$d, $1\text{--}4\,R_\oplus$). We also consider the TESS field rates of \citet{Cui2026} for an instrument-matched comparison for the upper half radius range (2--4$R_\oplus$) and the same period range ($1\text{--}10\,$d). Weighted to our sample of stars (8.4\% G and 91.6\% K/early-M dwarfs), the TESS rate is $\eta_{\rm C26}(2-4R_\oplus)=6.04\pm0.79\%$, versus $4.26\pm0.26\%$ from \citet{ZhuDong2021} for the same radius range.

Assuming isotropic $\icj$ distribution and no correlation between HSE and CJ, the baseline rate from \citet{ZhuDong2021} predicts $\bar{N}_{\rm exp}=1.16\pm0.05$ detections in the full parameter space, out of which seven were detected. In the radius range of 2--4$R_\oplus$, the rates of \citet{ZhuDong2021} and \citet{Cui2026} predict $0.72\pm0.04$ and $0.92\pm0.11$ HSE detections, respectively. For the same radius range, six HSEs were actually detected. The large differences between expected and actual numbers of detections confirms previous results that the presences of HSEs and CJs are likely correlated. The assumption about isotropic $\icj$ distribution has only marginal impact here, as has been shown in Section~\ref{sec:methods} and will be further detailed below.

\begin{figure}[t]
\centering
\includegraphics[width=\linewidth]{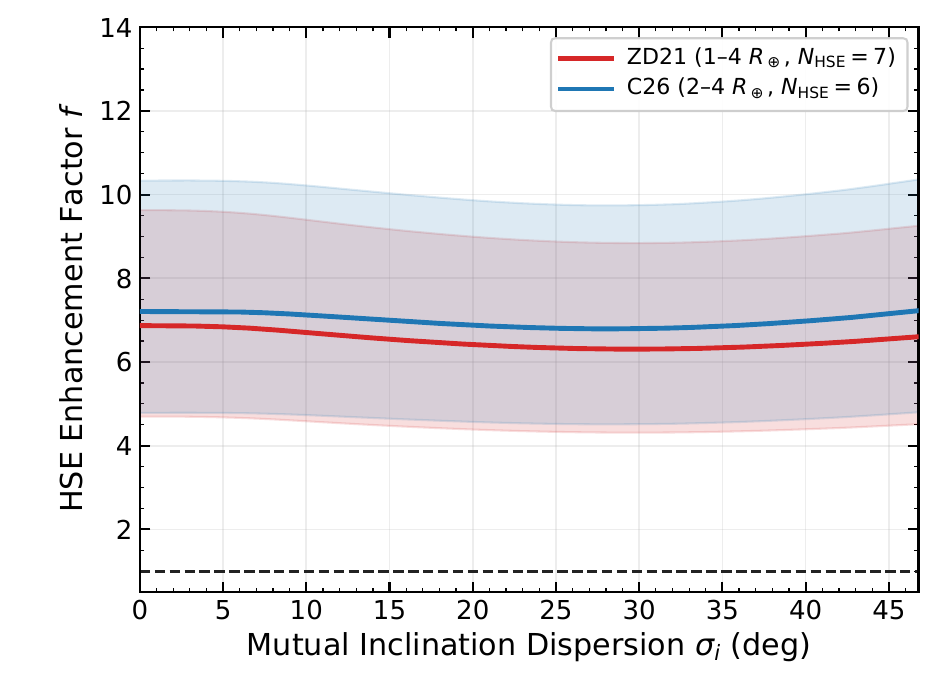}
\caption{HSE occurrence enhancement factor $f$ as a function of mutual inclination dispersion $\sigma_i$ for our 509-star Gaia DR4 CJ sample, derived from Equation~(\ref{eq:lik_rate}). The red solid curve and shaded 68\% credible band show our fiducial \citet{ZhuDong2021} baseline over $1\text{--}4\,R_\oplus$ ($N_{\rm HSE} = 7$), while the blue solid curve and shaded band show the spectral-type-weighted \citet{Cui2026} baseline over $2\text{--}4\,R_\oplus$ ($N_{\rm HSE} = 6$). The black dashed line denotes no enhancement ($f = 1$). Both baselines are nearly invariant across $\sigma_i$.}\label{fig:joint_post}
\end{figure}

We derive the posterior distribution of the enhancement factor $f$ following Equation~(\ref{eq:lik_rate}), and the results are shown in Figure~\ref{fig:joint_post} as a function of $\sigma_i$ for both \citet{ZhuDong2021} ($1\text{--}4\,R_\oplus$, $N_{\rm HSE} = 7$) and \citet{Cui2026} ($2\text{--}4\,R_\oplus$, $N_{\rm HSE} = 6$) rates. This figure confirms that the enhancement factor is nearly independent of the mutual inclination distribution. The key reason is that the $\icj$ of Gaia-selected sample follows closely the isotropic distribution, as shown in Figure~\ref{fig:mutual_incl}b, so that the inferred HSE inclinations, given by Equation~(\ref{eqn:ise}), also follow closely the isotropic distribution regardless of the mutual inclination distribution.

\begin{figure}[t]
\centering
\includegraphics[width=\columnwidth]{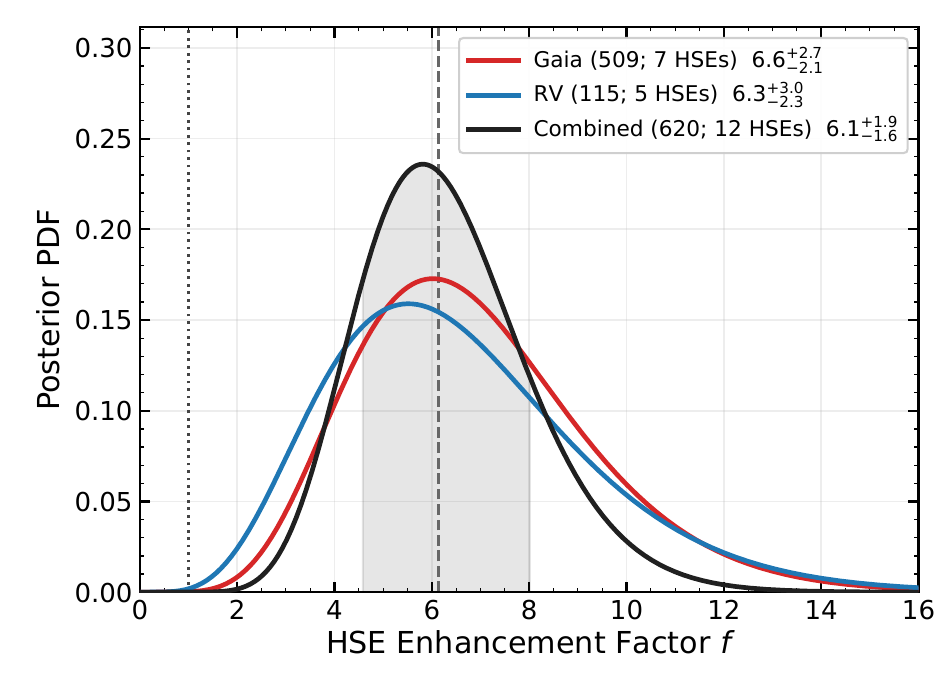}
\caption{Marginalized posterior distributions of the HSE occurrence enhancement factor $f$ from Equation~(\ref{eq:f_marg}) under the \citet{ZhuDong2021} field occurrence rate ($1\text{--}4\,R_\oplus$, $1\text{--}10\,$d) for the 509 Gaia-selected CJ hosts (red, 7 HSEs), the 115 RV-selected CJ hosts with $M_{\rm p} < 13\,M_{\rm J}$ (blue, 5 HSEs), and the 620 distinct hosts in the combined sample (black, 12 HSEs). Each curve is marginalized over the corresponding $\sigma_i$ posterior in Figure~\ref{fig:mutual_incl}(a). The dashed line and shaded region mark the median and central 68\% credible interval of the joint posterior, and the dotted line marks no enhancement ($f=1$). We discuss the RV and combined constraints in Section~\ref{sec:joint}.}\label{fig:enhancement_pdf}
\end{figure}

We can nevertheless marginalize the conditional posterior of the enhancement factor over the $\sigma_i$ posterior derived in Section~\ref{sec:sigmai} to obtain the final posterior distribution of $f$,
\begin{equation}\label{eq:f_marg}
p(f) = \int p(f \mid \sigma_i)\,p(\sigma_i)\,d\sigma_i .
\end{equation}
The resulting distribution is shown in Figure~\ref{fig:enhancement_pdf}. From this Gaia-selected CJ sample, we find the enhancement factor $f = 6.60^{+2.66}_{-2.09}$ using our default occurrence rate map from \citet{ZhuDong2021} ($1\text{--}4\,R_\oplus$, $N_{\rm HSE} = 7$). When switched to the TESS rate of \citet{Cui2026}, we have $f = 7.04^{+3.06}_{-2.37}$ for the $2\text{--}4\,R_\oplus$ radius bin. In both cases, the no-enhancement ($f=1$) hypothesis is rejected at $p = 2.1\times 10^{-4}$ and $4.5\times 10^{-4}$, corresponding to its rejection at 3.7$\sigma$ and 3.5$\sigma$, respectively.

Finally, adopting the observed average multiplicity $\bar{m} = 7/6$ among our six detected HSE hosts implies an intrinsic CJ-conditioned HSE host fraction of
\begin{equation}
P(\mathrm{HSE} \mid \mathrm{CJ}) = \frac{f\,\eta_{\rm ZD21}}{\bar{m}} = 76.5^{+30.8}_{-24.2}\% .\end{equation}
For the 2--4\,$R_\oplus$ radius range with observed average multiplicity 6/5, the \citet{Cui2026} rate yields $P(2\text{--}4\,R_\oplus\mid\mathrm{CJ}) = 35.4^{+15.4}_{-11.9}\%$. In other words, out of field GK-type stars with at least one CJ, about 77\% have close-in (orbital period $<10$ d) small planets with radii between 1--4$R_\oplus$, and about 35\% have close-in planets with radii between 2--4$R_\oplus$.
\footnote{This does not mean that 42\% of these stars have close-in planets with radii between 1--2$R_\oplus$, because planets in these two radius bins are not mutually exclusive.}
Overall, our nearly independent, Gaia-selected CJ sample confirms the strong positive HSE--CJ correlation found in the bright Sun-like RV sample of \citetalias{Liu2026}. 

\section{Joint Constraints with RV and Astrometry Samples}\label{sec:joint}

\citetalias{Liu2026} used the RV CJ sample to test the SE--CJ correlation and constrain the enhancement factor. While the results are in good agreement with those derived here, a key assumption in that study is that the orbital inclinations of the HSEs follow an isotropic distribution, which can now be tested with GDR4 epoch astrometry. In 123 of the 132 CJ systems studied in \citetalias{Liu2026}, a single planet, namely the known RV CJ, dominates the astrometric signal, allowing us to constrain its orbital inclination using the well known RV parameters without conducting the full joint modeling of RV and astrometry epoch data. More details about this method and its validation are given in Appendix~\ref{app:rv_incl}. To match the planetary mass threshold ($M_{\rm p} < 13\,M_{\rm J}$) of the Gaia DR4 gold sample, we exclude eight systems whose astrometric true masses exceed $13\,M_{\rm J}$, leaving 115 RV-selected CJ hosts. These 115 RV-selected CJ systems include all five transiting HSEs around four stars ($\pi$~Men, HD~50554, HD~219134, and HD~86226), and their CJ masses extend from the super-Jupiter-mass regime in the Gaia-selected sample to the sub-Jupiter-mass regime. This sample can therefore provide an independent confirmation of the SE--CJ correlation in a wider parameter space.

Compared to the isotropic distribution or the distribution of $\icj$ from Gaia-selected CJs, the RV-selected CJs slightly favor edge-on orbits. As shown in Figure~\ref{fig:mutual_incl}(b), 29/115 (25.2\%) have orbital inclinations within $10^\circ$ of edge-on, which is higher than the isotropic distribution (17\%) and the Gaia-selected $\icj$ distribution (14\%, Figure~\ref{fig:mutual_incl}b).

Even though the CJ inclinations differ in the two samples, those with detected transiting HSEs are more concentrated toward edge-on orbits in both samples, as also shown in Figure~\ref{fig:mutual_incl}(b). Following the methods of Section~\ref{sec:methods}, we find $\sigma_i=23.4^{+10.1}_{-7.0}{}^\circ$ for the RV-selected sample, as shown in Figure~\ref{fig:mutual_incl}(a). Restricting the RV sample to the 89 systems with inclination uncertainties smaller than $20^\circ$, we are left with three of the four HSE hosts, and this subsample yields a consistent constraint of \(\sigma_i=24.6^{+10.8}_{-7.6}{}^\circ\). These values are larger but statistically consistent with that inferred from the Gaia-selected sample.

To obtain a joint constraint, we remove the four overlapping systems from the RV sample and normalize Equation~(\ref{eqn:likelihood-sigmai}) separately for the 509 Gaia and 111 remaining RV hosts. For the mutual inclination distribution, the ten HSE hosts among these 620 systems yield $\sigma_i=16.7^{+5.2}_{-3.7}{}^\circ$, with a 95\% upper limit of $26.4^\circ$. The posterior distribution of $\sigma_i$ from this joint constraint is also shown in Figure~\ref{fig:mutual_incl}(a).

We also derive the marginalized enhancement factor for the 115 RV hosts and the combined 620-star sample on the same \citet{ZhuDong2021} field baseline (Figure~\ref{fig:enhancement_pdf}). For the RV sample, we again retain the metallicity correction of a factor of 1.3, because the RV CJ hosts are systematically metal-rich \citepalias{Liu2026}. The Gaia-selected CJ hosts exhibit a negligible metallicity offset relative to field stars, so a correction for the metallicity effect is not needed. Using the per-star TESS detection efficiencies from \citetalias{Liu2026} and marginalizing over the RV $\sigma_i$ posterior via Equation~(\ref{eq:f_marg}), we find the 115 RV hosts give an enhancement factor $f_{\rm RV} = 6.3^{+3.0}_{-2.3}$, in close agreement with the original value of \citetalias{Liu2026}. Using the combined sample of 620 unique CJ hosts, which yields $N_{\rm HSE} = 12$ transiting HSEs, and marginalizing over the joint $\sigma_i$ posterior, we find the enhancement factor
\begin{equation}
f_{\rm comb} = 6.1^{+1.9}_{-1.6} ,
\end{equation}
with a 95\% credible interval $3.4\text{--}10.2$. The no-enhancement hypothesis ($f=1$) is rejected at 4.8$\sigma$ level ($p = 1.9\times 10^{-6}$). Adopting the observed average multiplicity $\bar{m} = 12/10$ across the ten distinct HSE hosts, we find the conditional frequency
\begin{equation}
P(\mathrm{HSE}\mid\mathrm{CJ}) = 69^{+21}_{-18}\%.
\end{equation}
That is, about 69\% of stars with cold Jupiters also host at least one HSE.

The combination of the Gaia and the RV samples tells more than  an increased statistical significance to the correlation. As shown in Figure~\ref{fig:sample_mp}, the two samples are fairly complementary to each other in several aspects, especially CJ masses and HSE masses (or more precisely HSE radii). These are simply because the ground-based RV surveys have longer baseline and better precision and thus can detect more CJs in the sub-Jupiter-mass regime. The fact that the RV CJ hosts are typically brighter also explains why that sample is more sensitive to HSEs of smaller radii (Figure~\ref{fig:sensitivity} here vs.\ Figure 3 of \citetalias{Liu2026}). The consistent results between the two samples therefore suggest that the correlation between close-in small planets and distant giants is not limited to certain sub-types of planets within the parameter spaces studied here \citep[cf.][]{LefevreForjan2025, Chen2026}. We refer readers to \citetalias{Liu2026} for more in-depth discussions on this issue.

\section{Summary \& Discussion}\label{sec:discussion}

\subsection{Summary}\label{sec:summary}

We have conducted a uniform TESS transit search and statistical analysis of 509 cold Jupiter ($M_{\rm p} < 13\,M_{\rm J}$, $P > 300\,$d) hosts from the Gaia DR4 astrometric gold sample and identified seven transiting hot super-Earths ($1 \le R_{\rm p} \le 4\,R_\oplus$, $1 \le P \le 10\,$d) around six hosts. By combining this sample with 115 RV-selected CJ hosts ($M_{\rm p} < 13\,M_{\rm J}$) from \citetalias{Liu2026}, whose orbital inclinations are derived from Gaia DR4 epoch astrometry, we obtain a joint sample of 620 unique CJ hosts with 12 transiting HSEs around ten stars. Incorporating per-star TESS detection efficiencies and Gaia orbital inclinations into a joint statistical framework, we reach two main conclusions:

\begin{enumerate}
    \item \textit{Most CJ hosts have HSEs.}
    In the 509-star Gaia DR4 sample alone, HSE occurrence is enhanced by a factor of $f = 6.60^{+2.66}_{-2.09}$ relative to the occurrence of 1--4$R_\oplus$ HSEs around field stars. A similar enhancement factor ($f = 7.04^{+3.06}_{-2.37}$) is also obtained if the occurrence of 2--4$R_\oplus$ HSEs from TESS is used. These are in general agreement with the earlier results of \citetalias{Liu2026} using the RV sample. With the joint sample of 620 unique hosts, we find an enhancement factor of $6.1^{+1.9}_{-1.6}$, ruling out the no-enhancement case at $4.8\sigma$. This suggests that the fraction of CJ hosts with at least one HSE is $P(\mathrm{HSE} \mid \mathrm{CJ}) = 69^{+21}_{-18}\%$. Because the two samples are complementary in host spectral type, brightness, and planet masses, their agreement confirms that the strong HSE--CJ correlation holds broadly across the probed parameter space.

    \item \textit{Orbits of CJ and HSE are preferentially near-coplanar.}
    In both the Gaia and RV samples, CJs with detected transiting HSEs are strongly concentrated near edge-on orbits relative to their parent populations. By taking into account the inclination distribution of the full parent CJ sample and incorporating transit probabilities and TESS detection completeness into the mutual inclination modeling, we find the rms of mutual inclination distribution to be $\sigma_i = 12.7^{+6.5}_{-4.5}{}^\circ$, $23.4^{+10.1}_{-7.0}{}^\circ$, and $16.7^{+5.2}_{-3.7}{}^\circ$ for the Gaia sample, the RV sample, and the combined sample, respectively. We also confirm that inferred mutual inclination distribution does not significantly affect the inferred HSE enhancement factor, demonstrating that the observed HSE excess is intrinsic rather than any potential geometric selection effect.
\end{enumerate}

\subsection{Comparison with Previous Studies of the SE--CJ Correlation}\label{sec:gaia_comparison}

Our confirmation of the strong correlation between close-in SEs and distant CJs is in general agreement with earlier studies \citep[see][and references thereafter]{ZhuWu2018, Bryan2019}. There are nevertheless noticeable differences in the strength of the enhancement, as compiled and illustrated in recent papers by \citet{Lammers2026} and \citet{CuiDR42026}. Below we will limit our comparisons with these two studies to highlight the key points. 

Starting from a sample of about 290 K dwarfs hosting TESS transiting planets in the radius range 1--4$R_\oplus$ and periods up to $\sim$100\,d, \citet{Lammers2026} found that outer Gaia DR4 giants (predominantly $1$--$15\,M_{\rm J}$ at $1$--$4\,$au) are about three times more common than around 2,900 matched control stars. \citet{CuiDR42026} started from a broader catalog of $\sim 3,200$ Gaia DR4 giant-planet candidate hosts with periods beyond $100\,$d and masses up to $20\,M_{\rm J}$ and measured an enhancement of about four for their sub-Neptunes (defined as radii and periods in ranges of $2$--$4\,R_\oplus$ and $0.5$--$16\,$d, respectively). The stated uncertainties are generally large ($>30\%$ in both studies), but these studies suggest that, at least at the face values, the enhancement factor is smaller than reported in the present study.

The difference between our results and that of \citet{Lammers2026} may be because closer-in, hot SEs do show a stronger correlation with CJs than the warmer SEs. This may reflect that dynamical interactions among the long-period giants are less disruptive to the innermost, tightly bound small planets, allowing them to survive at increased probabilities compared to the wider-orbit small planets \citep[e.g.,][]{Hadden2026, Guo2026, Zheng2026}.
A similar effect may also apply to the comparison between our result and that of \citet{CuiDR42026}. It is also worth noting that, when the outer companions were restricted to the planetary regime ($<13\,M_{\rm J}$) or candidates of higher purity, \citet{CuiDR42026} did also report an increased enhancement factor.

\subsection{Inner--Outer Mutual Inclination and Dynamical Implications}\label{sec:mutual_incl_disc}

\begin{figure}[ht]
\centering
\includegraphics[width=\columnwidth]{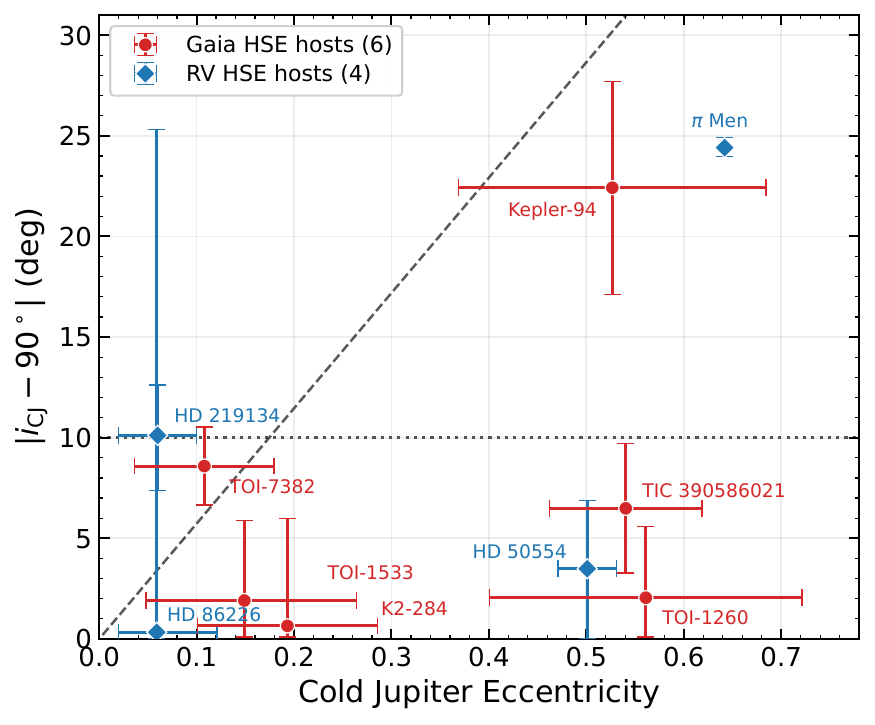}
\caption{Minimum mutual inclination, $|\icj - 90^\circ|$, versus cold Jupiter eccentricity, $e_{\rm CJ}$, for the ten systems with detected transiting HSEs in our combined sample (including six from Gaia DR4, shown in red circles, and four from RV, shown in blue diamonds). Because the official Gaia DR4 orbital solution for TOI-1533 fixes $e = 0$, its eccentricity shown here ($e_{\rm CJ} = 0.15^{+0.12}_{-0.10}$) is refitted from the Gaia DR4 epoch astrometry following \citet{sahlmann2026gaia}. The horizontal dotted line marks $|\icj - 90^\circ| = 10^\circ$, and the diagonal dashed line denotes $e_{\rm CJ} \approx |\icj - 90^\circ|$ (in radians).}\label{fig:inc_ecc}
\end{figure}

Our joint analysis of 620 CJ hosts yields a mutual inclination dispersion of $\sigma_i = 16.7^{+5.2}_{-3.7}{}^\circ$, with a 95\% upper limit of $26.4^\circ$. Accounting for the conversion between our rms definition and the Rayleigh/Fisher scale parameter $\kappa^{-1/2} \approx \sigma_i/\sqrt{2}$ (Equation~\ref{eqn:sigmai}), this result is broadly consistent with previous estimates from \textit{Kepler} transiting giants and RV occurrence rates \citep[$\sigma_i \approx 17^\circ$;][]{Masuda2020}, RV plus Hipparcos--Gaia astrometry \citep[$\sigma_i \approx 21^\circ$;][]{Xiao2026}, and recent GDR4 astrometric analyses of known transiting-planet hosts \citep[$\sigma_i \approx 20^\circ$;][]{Masuda2026}.

A key methodological feature of our analysis is that detection completeness and occurrence rate are explicitly incorporated into the mutual inclination modeling, whereas the previous studies did not. As discussed in \citet{Masuda2026}, Gaia astrometry mildly disfavors edge-on orbits (see also Figure~\ref{fig:mutual_incl}b), so omitting this completeness correction can bias inferred dispersions slightly upward, consistent with the larger value in \citet{Masuda2026} relative to our Gaia-only constraint ($\sim13^\circ$). Constructing our likelihood (Equation~\ref{eqn:likelihood-sigmai}) on the full parent CJ catalogs automatically absorbs any unknown Gaia or RV inclination selection, leaving only the well-characterized per-star TESS transit completeness to be modeled and allowing an unbiased joint fit of the Gaia and RV samples.

Finally, the nearly coplanar structure with a broad distribution of CJ eccentricities sheds light on the dynamical history of SE--CJ systems. Figure~\ref{fig:inc_ecc} shows the minimum mutual inclination $|\icj - 90^\circ|$ as a function of $e_{\rm CJ}$ for our ten CJs with detected HSEs. All five low-eccentricity CJs also lie at $|\icj - 90^\circ| \lesssim 10^\circ$, whereas the five high-eccentricity systems can be separated into two distinct groups. Kepler-94 and $\pi$~Men show large misalignments close to the $1:1$ relation ($e_{\rm CJ} \approx |\icj - 90^\circ|$ in radians), as naturally expected from planet--planet scattering experiments \citep[e.g.,][]{Chatterjee2008, Juric2008}. For the other group, which consists of HD~50554, TIC~390586021, and TOI-1260, the measured minimum mutual inclinations are substantially smaller compared to the CJ eccentricities ($\sim0.5$). While it is theoretically possible that the true mutual inclinations are much larger than the measured minimum values, the probability for this to occur is very low given that both HD~50554 and TOI-1260 host multiple transiting close-in small planets \citep{Lam2023, Liu2026}. Such a scenario is especially unlikely for HD~50554, in which the CJ is nearly coplanar with an outer, resolved debris disk \citep{hu2026threedimensional}. The small mutual inclination is therefore very likely real for this specific system. The dynamical origin of eccentric yet nearly coplanar CJs in such systems remains an open question.

\begin{acknowledgments}
Work by Q.L., Q.H., and W.Z.\ was supported by the National Natural Science Foundation of China (grant Nos.\ 12633012 and 12133005). 
This work presents results from the European Space Agency (ESA) space mission Gaia. Gaia data are being processed by the Gaia Data Processing and Analysis Consortium (DPAC). Funding for the DPAC is provided by national institutions, in particular the institutions participating in the Gaia MultiLateral Agreement (MLA). 
This paper also includes data collected by the TESS mission, which are publicly available from the Mikulski Archive for Space Telescopes (MAST). Funding for the TESS mission is provided by NASA's Science Mission Directorate. 
The authors used generative artificial intelligence tools to assist with coding, paper writing, and language polishing. All AI-assisted results have been carefully reviewed and verified by the authors, who take full responsibility for the accuracy and authenticity of all content.
\end{acknowledgments}

\appendix

\section{Orbital Inclinations of Cold Jupiters in the RV Sample}\label{app:rv_incl}

\begin{figure*}
    \centering
    \includegraphics[width=\linewidth]{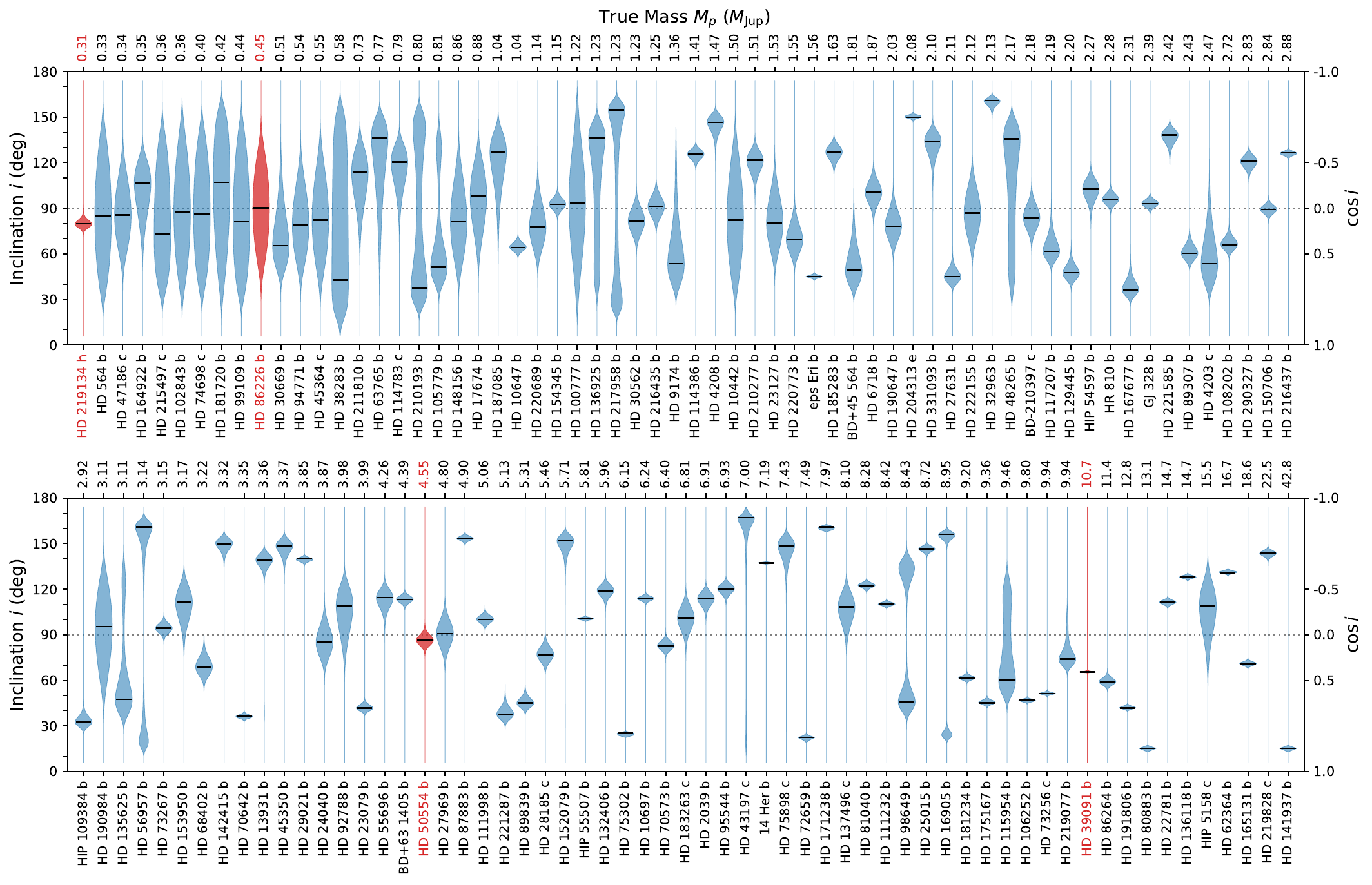}
    \caption{Marginalized posterior probability distributions of the orbital inclination $i$ for the 123 cold Jupiters in the RV sample, shown as vertical violin plots ordered by increasing MAP true mass from top-left to bottom-right. The short black horizontal segment within each violin marks the maximum a posteriori (MAP) inclination of $p(i)$. Systems hosting inner transiting small planets are highlighted in red. The bottom $x$-axis labels the planet name, while the top $x$-axis gives the true mass of each planet evaluated at its MAP inclination. The left $y$-axis shows the inclination in degrees and the right $y$-axis shows $\cos i$. The horizontal gray dotted line indicates $i = 90^{\circ}$ (an exactly edge-on orbit).}
    \label{fig:inc_violin}
\end{figure*}

\begin{figure*}
    \centering
    \includegraphics[width=0.85\linewidth]{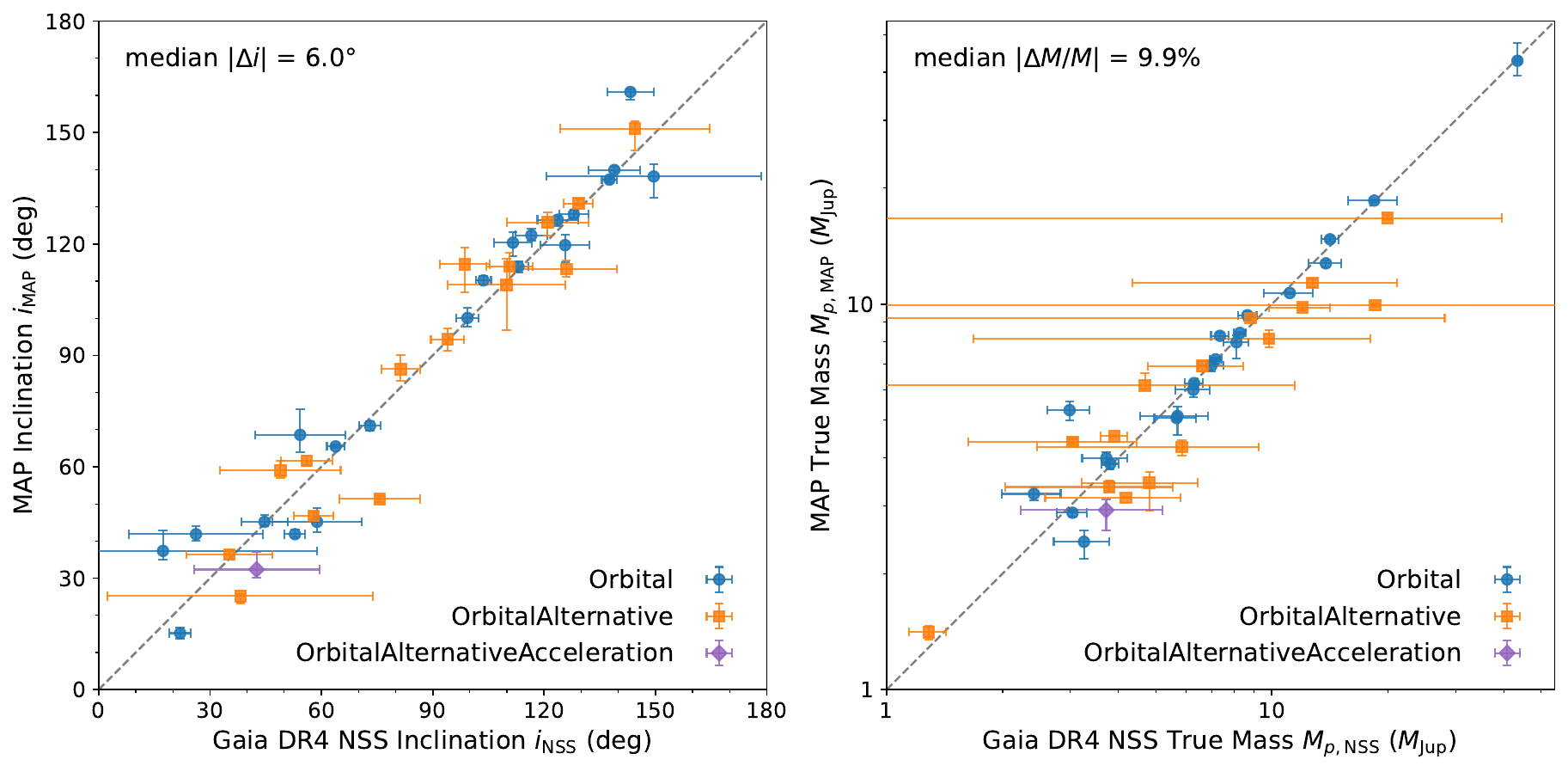}
    \caption{Comparison of our MAP orbital inclinations (\textit{left}) and inferred true planet masses (\textit{right}) with the inclinations reported in the Gaia DR4 non-single-star (NSS) catalogs and the corresponding true masses derived from the NSS orbital solutions (assuming a dark companion and the same host-star masses $M_\star$). Points are color-coded by the NSS solution type: \texttt{Orbital} (blue circles), \texttt{OrbitalAlternative} (orange squares), and \texttt{OrbitalAlternativeAcceleration} (purple diamonds). Error bars indicate the $1\sigma$ uncertainties. The gray dashed line marks the 1:1 relation. Our results are in good agreement with the NSS solutions, with a median absolute difference of $|\Delta i| = 6.0^{\circ}$ in inclination and a median relative difference of $|\Delta M/M| = 9.9\%$ in true mass.}
    \label{fig:nss_comparison}
\end{figure*}

\begin{deluxetable*}{lcrrrrrrcc}
\tablecaption{Adopted stellar and orbital parameters and posterior inclination and ascending node constraints. \label{tab:posterior}}
\tablehead{
\colhead{Name} &
\colhead{Planet} &
\colhead{$M_\star$} &
\colhead{$P$} &
\colhead{$a_0 \sin i$} &
\colhead{$e$} &
\colhead{$\omega$} &
\colhead{$T_{\rm p}$} &
\colhead{$i$} &
\colhead{$\Omega$} \\
\colhead{} &
\colhead{} &
\colhead{($M_\odot$)} &
\colhead{(yr)} &
\colhead{(au)} &
\colhead{} &
\colhead{(deg)} &
\colhead{(JD)} &
\colhead{(deg)} &
\colhead{(deg)}
}
\startdata
HR 810     & b & 1.34 & 0.8290 & 0.001574 & 0.14 & 309.00 & 2451492.800 & $96.01_{-3.41}^{+3.45}$    & $72.87_{-7.73}^{+7.10}$    \\
BD+45 564  & b & 0.81 & 0.8429 & 0.001340 & 0.12 &  70.31 & 2457721.419 & $52.43_{-9.91}^{+13.66}$   & $249.31_{-10.78}^{+11.36}$ \\
HD 92788   & b & 1.15 & 0.8920 & 0.003037 & 0.35 & 277.83 & 2455647.140 & $105.40_{-15.29}^{+12.55}$ & $56.16_{-10.23}^{+10.65}$  \\
HD 45364   & c & 0.82 & 0.9457 & 0.000576 & 0.02 & 244.00 & 2453306.000 & $83.81_{-24.28}^{+25.19}$  & $211.83_{-40.79}^{+56.53}$ \\
HD 63765   & b & 0.65 & 0.9802 & 0.000668 & 0.24 & 122.00 & 2454404.000 & $123.46_{-30.89}^{+18.31}$ & $131.41_{-24.32}^{+28.05}$ \\
HD 38283   & b & 1.37 & 0.9944 & 0.000305 & 0.41 & 219.00 & 2450802.600 & $56.60_{-26.07}^{+26.58}$  & $33.27_{-69.20}^{+64.31}$  \\
HD 100777  & b & 1.08 & 1.0486 & 0.001136 & 0.38 & 204.00 & 2454224.000 & $92.94_{-31.99}^{+31.49}$  & $213.18_{-46.96}^{+54.37}$ \\
HD 142415  & b & 1.07 & 1.0576 & 0.001578 & 0.50 & 255.00 & 2451519.000 & $149.48_{-4.35}^{+3.48}$   & $351.21_{-6.95}^{+6.75}$   \\
HD 99109   & b & 0.76 & 1.2027 & 0.000567 & 0.09 &   6.00 & 2451310.000 & $69.71_{-24.62}^{+29.67}$  & $282.28_{-42.13}^{+42.53}$ \\
HD 210277  & b & 1.01 & 1.2107 & 0.001387 & 0.48 & 305.00 & 2450988.200 & $120.41_{-7.36}^{+6.42}$   & $92.78_{-11.30}^{+10.90}$  \\
\dots & & & & & & & & & \\
\enddata
\tablecomments{Systems are sorted in ascending order of orbital period $P$, with $\omega$ wrapped to $[0^\circ, 360^\circ)$. Values of $i$ and $\Omega$ report the posterior median and $1\sigma$ (16th--84th percentile) uncertainties (computed from the mode containing the MAP estimate when the posterior is bimodal). Only the first 10 systems are shown here; the full table of 123 systems is available in machine-readable format.}
\end{deluxetable*}

To perform a homogeneous characterization of the orbital inclinations of CJs in the RV sample, we restrict our analysis to systems in which a single planet dominates the astrometric signal, defined such that its expected astrometric amplitude is at least five times larger than that of any other known planet in the same system.
Of the 132 systems in \citetalias{Liu2026}, only 9 are excluded, leaving 123 systems in our RV sample.

For these 123 hosts, we obtain Gaia DR4 identifiers by cross-matching their TIC numbers with SIMBAD to retrieve Gaia DR3 source IDs and mapping them to Gaia DR4 via \texttt{gaiadr4.\allowbreak dr3\_\allowbreak neighbourhood}.
Using these Gaia DR4 identifiers, we download the \texttt{epoch\_\allowbreak astrometry} time series and apply the filtering and binning procedures of \citet{sahlmann2026gaia} to the along-scan (AL) measurements.
Host-star masses ($M_\star$) and literature RV orbital solutions used to define the ``RV-determined parameters''---orbital period ($P$), projected astrometric semi-major axis ($a_0 \sin i$), eccentricity ($e$), argument of periastron ($\omega$), and time of periastron passage ($T_{\rm p}$)---were calculated from parameters retrieved from the NASA Exoplanet Archive (NEA) Planetary Systems Composite Parameters table \citep{PSCompPars, Christiansen2025} on December 18, 2026.\footnote{The argument of periastron ($\omega$) reported by NEA mixes planetary and stellar values, which differ by $180^{\circ}$. Because the astrometry is fully degenerate under $(\omega, \Omega)\rightarrow (\omega+\pi, \Omega+\pi)$, the inferred longitude of ascending node may be offset by $180^{\circ}$ as a result.}
Any missing values were retrieved from the original literature, and the outdated parameters for HD 50554 b and HD 219134 h were replaced with updated values from \citet{hu2026threedimensional} and \citet{Harada2025AJ}, respectively.

For the selected RV CJs, $P$, $a_0 \sin i$, $e$, $\omega$, and $T_{\rm p}$ are well constrained by RV observations, and the Gaia DR4 epoch astrometry primarily constrains the orbital inclination ($i$) and longitude of the ascending node ($\Omega$).
Adopting the coordinate convention of \citet{hu2026threedimensional} and holding the RV-determined parameters fixed, we evaluate the astrometric $\chi^2$ of the Gaia DR4 AL measurements across a uniform $200 \times 200$ grid spanning $\cos i \in [-1, 1]$ and $\Omega \in [0, 2\pi)$.
At each grid point, the five standard astrometric parameters ($\Delta\alpha^*$, $\Delta\delta$, $\mu_{\alpha^*}$, $\mu_\delta$, and $\varpi$) enter the AL model linearly and are solved directly via weighted linear least squares using \texttt{scipy.\allowbreak linalg.\allowbreak lstsq}.
Assuming uniform priors on $\cos i$ and $\Omega$, we compute the likelihood $\mathcal{L}(\cos i, \Omega) \propto \exp(-\Delta\chi^2/2)$, where $\Delta\chi^2 = \chi^2 - \chi^2_{\min}$, and marginalize over each parameter to obtain the one-dimensional posterior distributions of $\cos i$ (and equivalently $i$) and $\Omega$. This approach requires about 20 CPU seconds to finish one system, which is much faster than the joint fit with RV and epoch astrometry measurements.

Table~\ref{tab:posterior} summarizes the adopted stellar masses, RV-determined parameters, and resulting posterior constraints on $i$ and $\Omega$, reported as the posterior median and $1\sigma$ (16th--84th percentile) credible interval.
When a system exhibits a bimodal posterior distribution, which happens in a few cases, we isolate the mode containing the maximum a posterior (MAP) estimate and report the median and $1\sigma$ interval of that peak alone.
Figure~\ref{fig:inc_violin} displays the marginalized inclination posterior distributions for our sample of 123 CJs, ordered by increasing MAP true mass.
Even from a visual inspection, CJs in systems hosting inner transiting small planets identified in \citetalias{Liu2026} already show a clear tendency toward more edge-on orbits.

To validate our results, we cross-match the 123 systems in Table~\ref{tab:posterior} with the official Gaia DR4 non-single-star (NSS) orbital catalogs (\texttt{nss\_\allowbreak two\_\allowbreak body\_\allowbreak orbit}, \texttt{nss\_\allowbreak two\_\allowbreak body\_\allowbreak orbit\_\allowbreak supp}, \texttt{nss\_\allowbreak multiple\_\allowbreak orbits}, and \texttt{nss\_\allowbreak multiple\_\allowbreak orbits\_\allowbreak supp}).
Restricting the comparison to pure-astrometry orbital solutions (\texttt{Orbital}, \texttt{Orbital\discretionary{-}{}{}Alternative}, \texttt{Orbital\discretionary{-}{}{}Alternative\discretionary{-}{}{}Acceleration}, and \texttt{Orbital\discretionary{-}{}{}Poorly\discretionary{-}{}{}Constrained}) whose periods agree with the RV values within a factor of 2.5 and adopting the highest-priority solution in that order when multiple entries exist, we identify 37 planets with corresponding Gaia DR4 NSS solutions (21 from \texttt{Orbital}, 15 from \texttt{Orbital\discretionary{-}{}{}Alternative}, and 1 from \texttt{Orbital\discretionary{-}{}{}Alternative\discretionary{-}{}{}Acceleration}).
Figure~\ref{fig:nss_comparison} compares our MAP inclinations (left panel) and inferred true masses (right panel) against those derived independently from Gaia DR4 epoch astrometry alone, where the NSS true masses are computed under the dark-companion approximation using the same host-star masses $M_\star$.
Both quantities show good agreement, with a median absolute inclination difference of $|\Delta i| = 6.0^\circ$ and a median relative mass difference of $|\Delta M / M| = 9.9\%$. Our re-derived parameters also achieve much better precision compared to those given by Gaia because we fix the ``RV-determined parameters".

\bibliography{references}{}
\bibliographystyle{aasjournal}

\end{document}